\documentclass[14pt]{extarticle}

\usepackage[utf8]{inputenc}
\usepackage[T1]{fontenc}
\usepackage{lmodern}
\usepackage{amsmath,amssymb,amsthm}
\usepackage[margin=2.6cm]{geometry}
\usepackage{enumitem}
\usepackage{tikz}
\usepackage{placeins}
\usetikzlibrary{positioning,fit,calc}
\colorlet{acol}{blue!75!black}
\colorlet{bcol}{orange!85!black}
\colorlet{okcol}{green!45!black}
\colorlet{nocol}{red!70!black}
\newcommand{\mmu}{1.15}
\newcommand{\mmv}{1.35}
\newcommand{\mmw}{14pt}
\newcommand{\mmh}{25pt}
\newcommand{\mmfont}{\scriptsize}
\newcommand{\wst}[2]{\shortstack{$#1$\\[-0.5pt]$\bullet$\\[-0.5pt]$#2$}}
\newcommand{\wsto}[2]{\shortstack{$#1$\\[-0.5pt]\tikz[baseline=-0.6ex]\draw[fill=white,line width=0.6pt] (0,0) circle (0.46ex);\\[-0.5pt]$#2$}}
\tikzset{
  st/.style={rectangle,inner sep=0pt,minimum width=\mmw,minimum height=\mmh,font=\mmfont},
  gone/.style={circle,fill=black!18,inner sep=0pt,minimum size=2pt},
  acls/.style={draw=acol,thick,rounded corners=2pt,inner sep=2pt},
  bcls/.style={draw=bcol,thick,densely dashed,rounded corners=3pt,inner sep=4.5pt},
  bpoly/.style={draw=bcol,thick,densely dashed,rounded corners=4pt},
  mbox/.style={draw=black!45,rounded corners=3pt,inner sep=3pt},
  okbox/.style={draw=okcol,very thick,rounded corners=3pt,inner sep=3pt},
  nobox/.style={draw=nocol,very thick,rounded corners=3pt,inner sep=3pt},
  mv/.style={font=\footnotesize,align=center,inner sep=2pt},
  pics/mm/.style n args={5}{code={
    \pgfmathsetlengthmacro{\hx}{\mmw/2+4.5pt}
    \pgfmathsetlengthmacro{\hy}{\mmh/2+4.5pt}
    \coordinate (-sw) at ({-\mmu*1cm-\hx-1pt},{-0.5*\mmv*1cm-\hy-1pt});
    \coordinate (-ne) at ({\mmu*1cm+\hx+1pt},{0.5*\mmv*1cm+\hy+1pt});
    \ifnum#1=1 \node[st] (-w) at (0,{0.5*\mmv}) {\wsto{w_1}{\neg p}};\else \node[gone] (-w) at (0,{0.5*\mmv}) {};\fi
    \ifnum#2=1 \node[st] (-x) at (\mmu,{0.5*\mmv}) {\wst{w_2}{p}};\else \node[gone] (-x) at (\mmu,{0.5*\mmv}) {};\fi
    \ifnum#3=1 \node[st] (-v) at (\mmu,{-0.5*\mmv}) {\wst{w_3}{\neg p}};\else \node[gone] (-v) at (\mmu,{-0.5*\mmv}) {};\fi
    \ifnum#4=1 \node[st] (-u) at (0,{-0.5*\mmv}) {\wst{w_4}{p}};\else \node[gone] (-u) at (0,{-0.5*\mmv}) {};\fi
    \ifnum#5=1 \node[st] (-z) at ({-\mmu},{-0.5*\mmv}) {\wst{w_5}{p}};\else \node[gone] (-z) at ({-\mmu},{-0.5*\mmv}) {};\fi
    \def\fl{}\ifnum#1=1 \edef\fl{\fl(-w)}\fi\ifnum#2=1 \edef\fl{\fl(-x)}\fi
    \ifx\fl\empty\else\node[acls,fit=\fl] {};\fi
    \def\fl{}\ifnum#4=1 \edef\fl{\fl(-u)}\fi\ifnum#3=1 \edef\fl{\fl(-v)}\fi
    \ifx\fl\empty\else\node[acls,fit=\fl] {};\fi
    \ifnum#5=1 \node[acls,fit=(-z)] {};\fi
    \def\fl{}\ifnum#2=1 \edef\fl{\fl(-x)}\fi\ifnum#3=1 \edef\fl{\fl(-v)}\fi
    \ifx\fl\empty\else\node[bcls,fit=\fl] {};\fi
    \ifnum\numexpr#1+#4+#5\relax=3
      \draw[bpoly] ($(-w)+(\hx,\hy)$) -- ($(-w)+(-\hx,\hy)$) -- ($(-z)+(-\hx,\hy)$) -- ($(-z)+(-\hx,-\hy)$) -- ($(-u)+(\hx,-\hy)$) -- cycle;
    \else
      \ifnum\numexpr#1*#5*(1-#4)\relax=1
        \draw[bpoly] ($(-w)+(\hx,\hy)$) -- ($(-w)+(-\hx,\hy)$) -- ($(-z)+(-\hx,\hy)$) -- ($(-z)+(-\hx,-\hy)$) -- ($(-z)+(\hx,-\hy)$) -- ($(-w)+(\hx,-\hy)$) -- cycle;
      \else
        \def\fl{}\ifnum#1=1 \edef\fl{\fl(-w)}\fi\ifnum#4=1 \edef\fl{\fl(-u)}\fi\ifnum#5=1 \edef\fl{\fl(-z)}\fi
        \ifx\fl\empty\else\node[bcls,fit=\fl] {};\fi
      \fi
    \fi
  }}
}
\newcommand{\mframe}[2]{\node[#2,fit=(#1-sw)(#1-ne)] (#1box) {};}
\newcommand{\amove}[1]{\textcolor{acol}{$a$: #1}}
\newcommand{\bmove}[1]{\textcolor{bcol}{$b$: #1}}
\usepackage[colorlinks=true,linkcolor=blue!50!black,citecolor=green!40!black,urlcolor=blue!50!black]{hyperref}

\newtheorem{theorem}{Theorem}
\newtheorem{lemma}{Lemma}
\theoremstyle{definition}
\newtheorem{definition}{Definition}
\newtheorem{conjecture}{Conjecture}
\theoremstyle{remark}
\newtheorem{remark}{Remark}

\newcommand{\Ag}{A}
\newcommand{\Lel}{\mathcal{L}_{\mathit{EL}}}
\newcommand{\M}{M}
\newcommand{\Kh}{\hat{K}}
\newcommand{\cdia}[1]{\langle\![#1]\!\rangle}
\newcommand{\cbox}[1]{[\!\langle #1\rangle\!]}
\newcommand{\gdia}[1]{\langle #1\rangle}
\newcommand{\ext}[2]{[\![#1]\!]_{#2}}
\newcommand{\cls}[2]{[#1]_{#2}}
\newcommand{\fA}{(4_{\cdia{G}})}

\title{Two consecutive coalition announcements\\ can do more than one}
\author{Vitaliy Dolgorukov\\[2pt]
\normalsize International Laboratory for Logic, Linguistics and Formal Philosophy \\ HSE University, Moscow\\
{\normalsize\texttt{vdolgorukov@gmail.com}}}
\date{\today}

\begin{document}
\maketitle

\begin{abstract}
In coalition announcement logic (CAL), $\cdia{G}\varphi$ says that coalition $G$ has a truthful public announcement such that $\varphi$ holds afterwards, whatever the remaining agents announce at the same time. Whether two consecutive announcements of the same coalition can always be replaced by a single one, that is, whether $\cdia{G}\cdia{G}\varphi\to\cdia{G}\varphi$ is valid, has been an open question. We show that this formula is not valid. The counterexample is a model with five states, two agents and one propositional variable.
\end{abstract}


\section{Introduction}

Group announcement logic (GAL) \cite{ABvDS10} and coalition announcement logic (CAL) \cite{AvD08} extend public announcement logic with quantifiers over what agents can announce. In GAL, $\gdia{G}\varphi$ means that the agents in $G$ have a joint truthful announcement after which $\varphi$ holds. In CAL, $\cdia{G}\varphi$ means that the agents in $G$ have a joint truthful announcement such that $\varphi$ holds afterwards whatever the agents outside $G$ announce simultaneously. In GAL a two-step strategy can always be executed in one step: $\gdia{G}\gdia{H}\varphi\to\gdia{G\cup H}\varphi$ and, as a special case, $\gdia{G}\gdia{G}\varphi\to\gdia{G}\varphi$ are valid \cite{ABvDS10}.

This note is about the analogous formula of CAL:
\[
\fA\quad \cdia{G}\cdia{G}\varphi\to\cdia{G}\varphi .
\]
Reading $\cdia{G}$ as a diamond, $\fA$ is the analogue of the modal axiom~4, $\Diamond\Diamond\varphi\to\Diamond\varphi$, for the operator $\cdia{G}$; its counterpart $\gdia{G}\gdia{G}\varphi\to\gdia{G}\varphi$ for GAL is valid, as noted above.

\paragraph{History of the question.}
The validity of $\fA$ is posed as an open question in \cite{GA18}, where it is conjectured that $\fA$ is not valid. The question is also discussed in Galimullin's thesis \cite[Section~5.1.1]{Gal19} and in \cite[Section~3.1]{Gal21}. There the conjecture is motivated as follows: a single announcement of $G$ would have to anticipate all simultaneous announcements of the other agents, and this seems implausible in the general (infinite) case. A weaker property is known to hold: $\cdia{G}\cdia{G}\varphi\to\cbox{\Ag\setminus G}\varphi$ is valid, where $\cbox{H}\varphi:=\neg\cdia{H}\neg\varphi$ \cite{GA18,Gal19,Gal21}. We are not aware of later work that settles the question.

\paragraph{Result.}
Formula $\fA$ is not valid (Theorem~\ref{thm:gg}), and this holds for every set of agents and every coalition $G$ with $\varnothing\neq G\neq\Ag$ (Remark~\ref{rem:more}). We conjecture that for two agents no counterexample has fewer than five states (Conjecture~\ref{conj:min}). The counterexample has five states, two agents and one propositional variable, so no infinite model is needed. Since $\fA$ is the instance $H=G$ of $\cdia{G}\cdia{H}\varphi\to\cdia{G\cup H}\varphi$, this formula is not valid either.

The idea behind the counterexample is that the first announcement of the coalition can destroy information which the opponents need in order to make a certain announcement later. If the opponents want to make that announcement, they have to make it in the first round. The coalition then sees what they did and reacts in the second round. In a single round the coalition moves simultaneously with the opponents and cannot react.

\section{Preliminaries}

Let $\Ag$ be a finite non-empty set of agents and $\mathit{Prop}$ a countable set of propositional variables. A model is a tuple $\M=(W,\{\sim_i\}_{i\in\Ag},V)$ where $W\neq\varnothing$, every $\sim_i$ is an equivalence relation on $W$ and $V:\mathit{Prop}\to\mathcal{P}(W)$. We write $\cls{w}{i}$ for the $\sim_i$-class of $w$. The epistemic language $\Lel$ is built from variables by Boolean connectives and the operators $K_i$, $i\in\Ag$; we put $\Kh_i\varphi:=\neg K_i\neg\varphi$. For a formula $\psi$, $\ext{\psi}{\M}$ is the set of states of $\M$ where $\psi$ is true, and $\M^\psi$ is the restriction of $\M$ to $\ext{\psi}{\M}$.

For $G\subseteq\Ag$ let
\[
\Lel^G:=\Bigl\{\textstyle\bigwedge_{i\in G}K_i\psi_i \;:\; \psi_i\in\Lel \text{ for all } i\in G\Bigr\},
\]
where the empty conjunction is $\top$. These are the announcements available to $G$: every agent in $G$ announces a formula it knows. The language of CAL extends $\Lel$ with $[\psi]\varphi$ and $\cdia{G}\varphi$ for $G\subseteq\Ag$, with the following truth conditions \cite{AvD08,Gal21}:
\begin{align*}
\M,w\models[\psi]\varphi &\iff \M,w\models\psi\ \text{implies}\ \M^\psi,w\models\varphi,\\
\M,w\models\cdia{G}\varphi &\iff \text{there is } \psi_G\in\Lel^G \text{ with } \M,w\models\psi_G \text{ such that for all } \chi\in\Lel^{\Ag\setminus G}:\\
&\qquad\ \M,w\models\chi\ \text{implies}\ \M^{\psi_G\wedge\chi},w\models\varphi .
\end{align*}
A formula of $\Lel^G$ that is true at $w$ is called a \emph{move} of $G$ at $w$ (in $\M$); the agents in $\Ag\setminus G$ are the \emph{opponents} of $G$. The formula $\bigwedge_{i\in G}K_i\top$ is the \emph{trivial move}; announcing it does not change the model.

\begin{lemma}\label{lem:moves}
If $\M,w\models K_i\theta$, then $\ext{K_i\theta}{\M}$ is a union of $\sim_i$-classes and contains $\cls{w}{i}$.
\end{lemma}

\begin{proof}
Since $\sim_i$ is an equivalence relation, $K_i\theta$ has the same truth value in any two $\sim_i$-related states. So its extension is a union of $\sim_i$-classes, and it contains $\cls{w}{i}$ because $K_i\theta$ is true at $w$.
\end{proof}

\section{The counterexample}

In this section let $\Ag=\{a,b\}$, and write $\cdia{a}$ for $\cdia{\{a\}}$. Then $\Lel^{\{a\}}=\{K_a\psi:\psi\in\Lel\}$ and $\Lel^{\{b\}}=\{K_b\chi:\chi\in\Lel\}$. So the truth condition of $\cdia{a}$ takes the following form, on which the proof of Theorem~\ref{thm:gg} is based: for every model $\M$ and every state $w$ of $\M$,
\begin{equation}\label{eq:star}
\M,w\models\cdia{a}\varphi\iff\exists\psi\in\Lel\ \forall\chi\in\Lel:\ \M,w\models K_a\psi\wedge[K_a\psi\wedge K_b\chi]\varphi .
\end{equation}
Indeed, $\M,w\models K_a\psi\wedge[K_a\psi\wedge K_b\chi]\varphi$ says that $K_a\psi$ is true at $w$ and that, if $K_b\chi$ is true at $w$ as well, then $\varphi$ is true at $w$ in $\M^{K_a\psi\wedge K_b\chi}$.

\begin{definition}\label{def:m5}
From now on $\M$ denotes the following model. It has the states $w_1,w_2,w_3,w_4,w_5$. The variable $p$ is true exactly in $w_2$, $w_4$ and $w_5$; every other variable is false in all states. The classes of $a$ are $\{w_1,w_2\}$, $\{w_3,w_4\}$, $\{w_5\}$. The classes of $b$ are $\{w_1,w_4,w_5\}$, $\{w_2,w_3\}$.
\end{definition}

\begin{figure}[h]
\centering
\begin{tikzpicture}
\renewcommand{\mmu}{2.3}\renewcommand{\mmv}{2.5}\renewcommand{\mmw}{22pt}\renewcommand{\mmh}{38pt}\renewcommand{\mmfont}{\normalsize}
\pic (F) at (0,0) {mm={1}{1}{1}{1}{1}};
\node at ($(F-w)+(0,33pt)$) {\textcolor{acol}{$\alpha$}, \textcolor{bcol}{$\beta$}};
\node at ($(F-x)+(0,33pt)$) {\textcolor{acol}{$\alpha$}};
\node at ($(F-v)+(0,-33pt)$) {\textcolor{acol}{$\alpha$}};
\node at ($(F-u)+(0,-33pt)$) {\textcolor{acol}{$\alpha$}, \textcolor{bcol}{$\beta$}};
\node at ($(F-z)+(0,-33pt)$) {\textcolor{bcol}{$\beta$}};
\end{tikzpicture}
\caption{The model $\M$. Solid blue rectangles are the equivalence classes of $a$, dashed orange shapes are the equivalence classes of $b$. Each state is drawn as a dot, with its name above it and the value of $p$ below it. The state $w_1$, at which the formulas are evaluated, is drawn as a white dot. The labels $\alpha$ and $\beta$ mark the states in which the formulas $\alpha=K_a\neg K_ap$ and $\beta=K_b\Kh_bK_ap$ from the proof of Theorem~\ref{thm:gg} are true.}\label{fig:m5}
\end{figure}
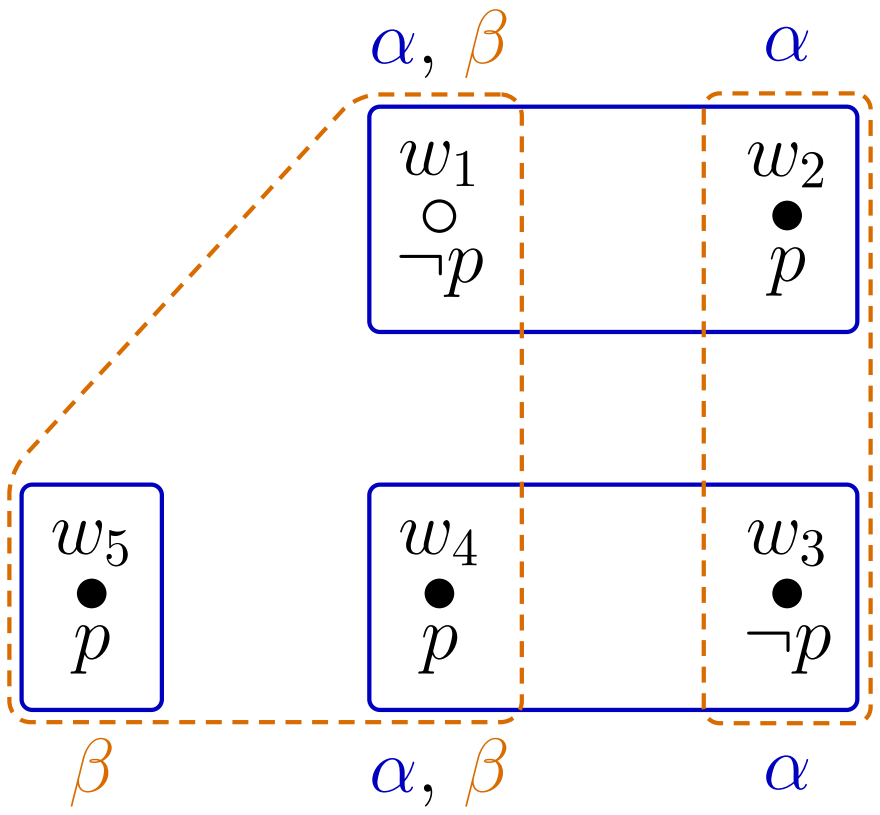

\begin{theorem}\label{thm:gg}
Let $\varphi:=\Kh_ap\leftrightarrow\Kh_bp$. Then
\[
\M,w_1\models\cdia{a}\cdia{a}\varphi\qquad\text{and}\qquad \M,w_1\not\models\cdia{a}\varphi .
\]
Hence the instance of $\fA$ with $\Ag=\{a,b\}$ and $G=\{a\}$ is false at $(\M,w_1)$, so $\fA$ is not valid.
\end{theorem}

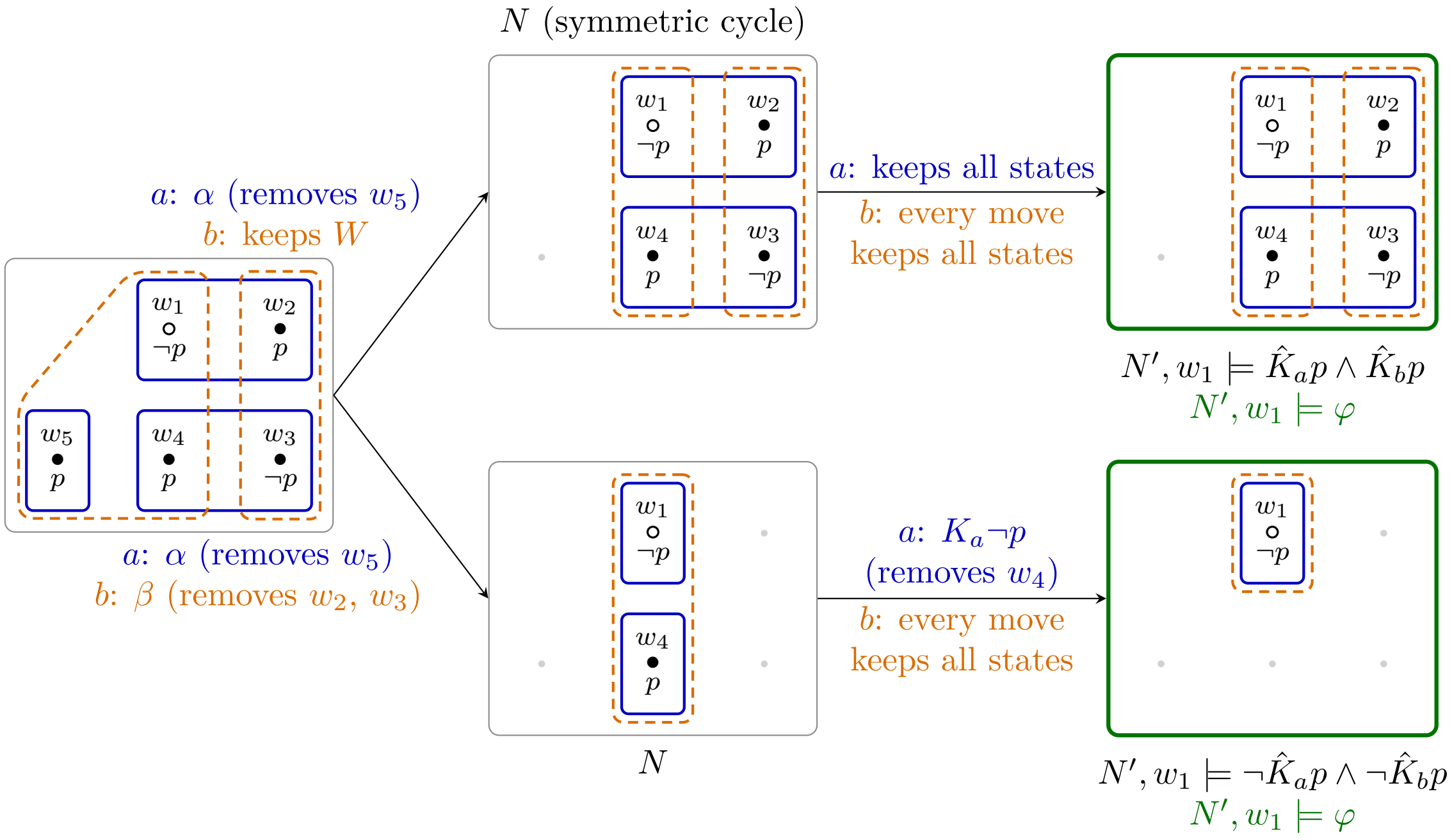
\begin{figure}[!h]
\centering
\begin{tikzpicture}[>=stealth]
\pic (R) at (0,0) {mm={1}{1}{1}{1}{1}};
\pic (N1) at (5.0,2.1) {mm={1}{1}{1}{1}{0}};
\pic (N2) at (5.0,-2.1) {mm={1}{0}{0}{1}{0}};
\pic (O1) at (11.4,2.1) {mm={1}{1}{1}{1}{0}};
\pic (O2) at (11.4,-2.1) {mm={1}{0}{0}{0}{0}};
\mframe{R}{mbox}\mframe{N1}{mbox}\mframe{N2}{mbox}\mframe{O1}{okbox}\mframe{O2}{okbox}
\draw[->] (Rbox.east) -- coordinate[pos=0.62] (m1) (N1box.west);
\draw[->] (Rbox.east) -- coordinate[pos=0.62] (m2) (N2box.west);
\node[mv,anchor=south east] at ([yshift=3pt]m1) {\amove{$\alpha$ (removes $w_5$)}\\ \bmove{keeps $W$}};
\node[mv,anchor=north east] at ([yshift=-3pt]m2) {\amove{$\alpha$ (removes $w_5$)}\\ \bmove{$\beta$ (removes $w_2$, $w_3$)}};
\draw[->] (N1box.east) -- node[mv,above] {\amove{keeps all states}} node[mv,below] {\bmove{every move}\\ \textcolor{bcol}{keeps all states}} (O1box.west);
\draw[->] (N2box.east) -- node[mv,above] {\amove{$K_a\neg p$}\\ \textcolor{acol}{(removes $w_4$)}} node[mv,below] {\bmove{every move}\\ \textcolor{bcol}{keeps all states}} (O2box.west);
\node[mv,above=2pt of N1box] {$N$ (symmetric cycle)};
\node[mv,below=2pt of N2box] {$N$};
\node[mv,below=2pt of O1box] {$N',w_1\models\Kh_ap\wedge\Kh_bp$\\ \textcolor{okcol}{$N',w_1\models\varphi$}};
\node[mv,below=2pt of O2box] {$N',w_1\models\neg\Kh_ap\wedge\neg\Kh_bp$\\ \textcolor{okcol}{$N',w_1\models\varphi$}};
\end{tikzpicture}
\caption{Two rounds: $\cdia{a}\cdia{a}\varphi$ is true at $w_1$. In the first round $a$ announces $K_a\psi=\alpha=K_a\neg K_ap$; the two branches are the two possible extensions of a simultaneous announcement $K_b\chi$ that is true at $w_1$, and $N=\M^{\alpha\wedge K_b\chi}$ is the resulting model. In the second round $a$ announces $K_a\psi'$ with $\psi'=\top$ in the upper branch and $\psi'=\neg p$ in the lower branch, and every announcement $K_b\chi'$ that is true at $w_1$ is true in all remaining states. Below each final model $N':=N^{K_a\psi'\wedge K_b\chi'}$ the truth values of $\Kh_ap$, $\Kh_bp$ and $\varphi$ at $w_1$ are given.}\label{fig:two}
\end{figure}

\begin{proof}
\emph{Extensions.} The formula $K_ap$ is true only in $w_5$, since the class $\{w_1,w_2\}$ contains the $\neg p$-state $w_1$ and the class $\{w_3,w_4\}$ contains the $\neg p$-state $w_3$. Hence
\[
\ext{K_b\Kh_bK_ap}{\M}=\{w_1,w_4,w_5\}\qquad\text{and}\qquad\ext{K_a\neg K_ap}{\M}=\{w_1,w_2,w_3,w_4\}.
\]
We write $\beta:=K_b\Kh_bK_ap$ and $\alpha:=K_a\neg K_ap$. By Lemma~\ref{lem:moves}, for every $\chi\in\Lel$ with $\M,w_1\models K_b\chi$ the extension of $K_b\chi$ is $\{w_1,w_4,w_5\}$ or $W$, and for every $\psi\in\Lel$ with $\M,w_1\models K_a\psi$ the extension of $K_a\psi$ is a union of classes of $a$ that contains $\{w_1,w_2\}$. In a submodel that contains $w_1$, the truth value of $\varphi$ at $w_1$ depends only on which of the states $w_2,w_4,w_5$ are present: $\Kh_ap$ holds iff $w_2$ is present, and $\Kh_bp$ holds iff $w_4$ or $w_5$ is present.

\emph{$\cdia{a}\varphi$ is false at $w_1$} (Figure~\ref{fig:one}). By \eqref{eq:star} we have to find, for every $\psi\in\Lel$, a formula $\chi\in\Lel$ such that $\M,w_1\not\models K_a\psi\wedge[K_a\psi\wedge K_b\chi]\varphi$. Let $\psi\in\Lel$. If $K_a\psi$ is false at $w_1$, any $\chi$ will do. Otherwise let $X:=\ext{K_a\psi}{\M}$.

If $X$ contains $w_4$ or $w_5$, let $\chi:=\Kh_bK_ap$, so that $K_b\chi=\beta$. Then $K_a\psi\wedge K_b\chi$ is true at $w_1$, and the model $\M^{K_a\psi\wedge K_b\chi}$ has the domain $X\cap\{w_1,w_4,w_5\}$. In it the state $w_2$ is absent and $w_4$ or $w_5$ is present, so $\varphi$ is false at $w_1$. Hence $\M,w_1\not\models[K_a\psi\wedge K_b\chi]\varphi$.

Otherwise $X=\{w_1,w_2\}$. Let $\chi:=\top$. Then $K_a\psi\wedge K_b\chi$ is true at $w_1$, and $\M^{K_a\psi\wedge K_b\chi}$ has the domain $\{w_1,w_2\}$. In it $w_2$ is present and $w_4$, $w_5$ are absent, so $\varphi$ is false at $w_1$, and again $\M,w_1\not\models[K_a\psi\wedge K_b\chi]\varphi$.

\begin{figure}[!ht]
\centering
\begin{tikzpicture}[>=stealth]
\pic (R) at (0,0) {mm={1}{1}{1}{1}{1}};
\pic (A) at (-5.7,-4.7) {mm={1}{1}{0}{0}{0}};
\pic (B) at (-1.9,-4.7) {mm={1}{0}{0}{1}{0}};
\pic (C) at (1.9,-4.7) {mm={1}{0}{0}{0}{1}};
\pic (D) at (5.7,-4.7) {mm={1}{0}{0}{1}{1}};
\mframe{R}{mbox}\mframe{A}{nobox}\mframe{B}{nobox}\mframe{C}{nobox}\mframe{D}{nobox}
\node[font=\footnotesize,left=2pt of Rbox] {$\M$};
\node[mv,above=3pt of Abox] (Al) {\amove{keeps $\{w_1,w_2\}$}\\ \bmove{keeps $W$}};
\node[mv,above=3pt of Bbox] (Bl) {\amove{$\alpha$, keeps $\{w_1,w_2,w_3,w_4\}$}\\ \bmove{$\beta$}};
\node[mv,above=3pt of Cbox] (Cl) {\amove{keeps $\{w_1,w_2,w_5\}$}\\ \bmove{$\beta$}};
\node[mv,above=3pt of Dbox] (Dl) {\amove{keeps $W$}\\ \bmove{$\beta$}};
\draw[->] ([xshift=-24pt]Rbox.south) -- (Al.north);
\draw[->] ([xshift=-8pt]Rbox.south) -- (Bl.north);
\draw[->] ([xshift=8pt]Rbox.south) -- (Cl.north);
\draw[->] ([xshift=24pt]Rbox.south) -- (Dl.north);
\node[mv,below=2pt of Abox] {$\M',w_1\models\Kh_ap\wedge\neg\Kh_bp$\\ \textcolor{nocol}{$\M',w_1\not\models\varphi$}};
\node[mv,below=2pt of Bbox] {$\M',w_1\models\neg\Kh_ap\wedge\Kh_bp$\\ \textcolor{nocol}{$\M',w_1\not\models\varphi$}};
\node[mv,below=2pt of Cbox] {$\M',w_1\models\neg\Kh_ap\wedge\Kh_bp$\\ \textcolor{nocol}{$\M',w_1\not\models\varphi$}};
\node[mv,below=2pt of Dbox] {$\M',w_1\models\neg\Kh_ap\wedge\Kh_bp$\\ \textcolor{nocol}{$\M',w_1\not\models\varphi$}};
\end{tikzpicture}
\caption{One round: $\cdia{a}\varphi$ is false at $w_1$. For each of the four possible extensions of $K_a\psi$ (blue) there is an answer $K_b\chi$ of $b$ (orange) after which $\varphi$ is false at $w_1$: either a move with extension $W$, such as the trivial move $K_b\top$, or $\beta=K_b\Kh_bK_ap$, which keeps $\{w_1,w_4,w_5\}$. As in Figure~\ref{fig:m5}, solid blue rectangles are the classes of $a$ and dashed orange shapes are the classes of $b$ in each model, and small grey dots without a name are removed states. Below each resulting model $\M':=\M^{K_a\psi\wedge K_b\chi}$ the truth values of $\Kh_ap$, $\Kh_bp$ and $\varphi$ at $w_1$ are given.}\label{fig:one}
\end{figure}
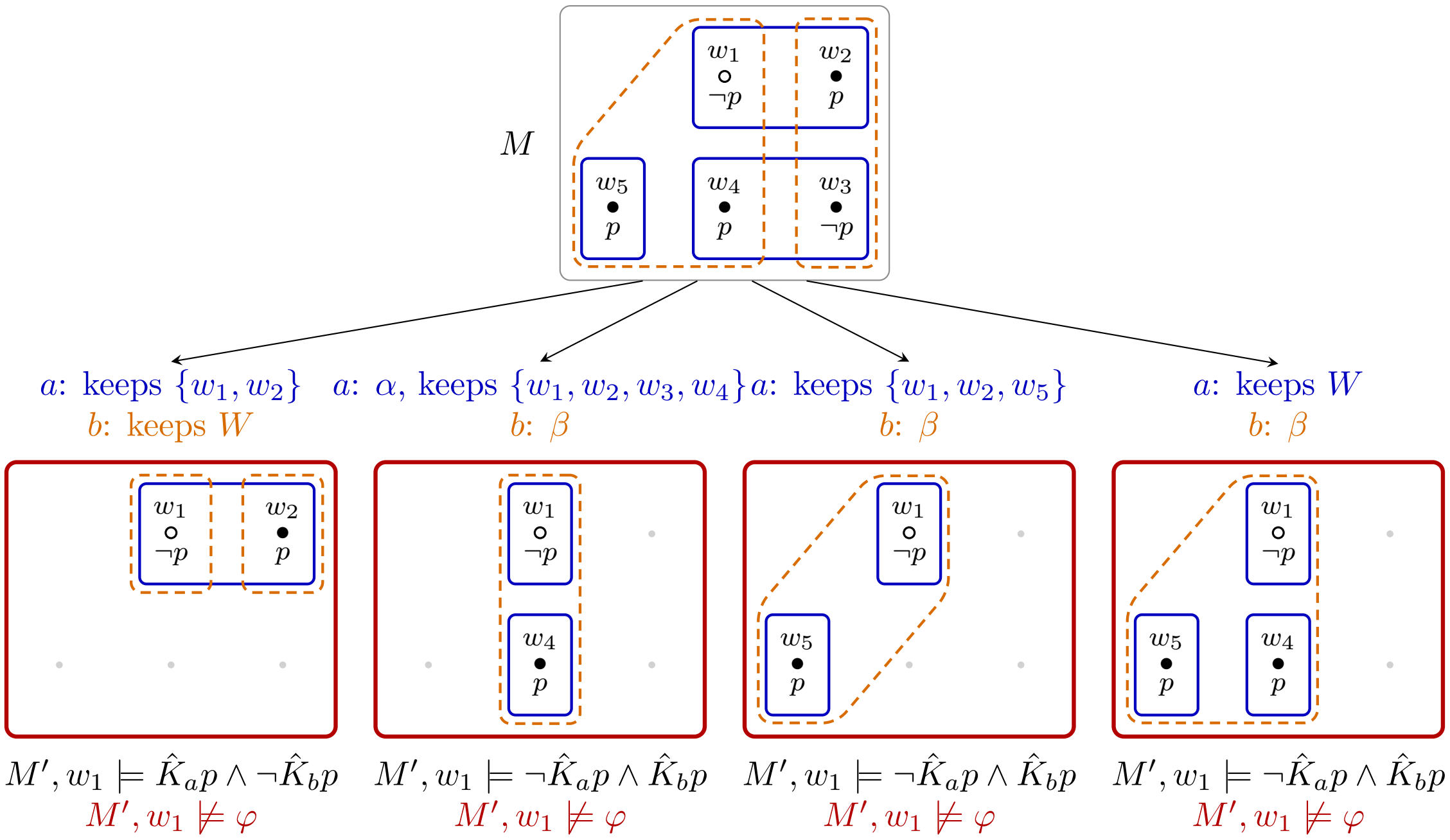

\emph{$\cdia{a}\cdia{a}\varphi$ is true at $w_1$} (Figure~\ref{fig:two}). By \eqref{eq:star} applied to the formula $\cdia{a}\varphi$, we have to find $\psi\in\Lel$ such that $\M,w_1\models K_a\psi\wedge[K_a\psi\wedge K_b\chi]\cdia{a}\varphi$ for all $\chi\in\Lel$. Let $\psi:=\neg K_ap$, so that $K_a\psi=\alpha$; it is true at $w_1$. Let $\chi\in\Lel$. If $K_b\chi$ is false at $w_1$, then $[\alpha\wedge K_b\chi]\cdia{a}\varphi$ is true at $w_1$ trivially. Otherwise let $N:=\M^{\alpha\wedge K_b\chi}$; we have to show $N,w_1\models\cdia{a}\varphi$. By \eqref{eq:star}, now applied in $N$, it suffices to find $\psi'\in\Lel$ such that
\begin{equation}\label{eq:second}
N,w_1\models K_a\psi'\wedge[K_a\psi'\wedge K_b\chi']\varphi\qquad\text{for all }\chi'\in\Lel .
\end{equation}
There are two cases, according to the extension of $K_b\chi$ in $\M$.

Case 1: $\ext{K_b\chi}{\M}=W$. Then $N$ has the states $w_1,w_2,w_3,w_4$. In $N$ the classes of $a$ are $\{w_1,w_2\}$ and $\{w_3,w_4\}$, and the classes of $b$ are $\{w_1,w_4\}$ and $\{w_2,w_3\}$. We claim that every formula $\theta\in\Lel$ has, in $N$, the same truth value at $w_1$ as at $w_3$, and the same truth value at $w_2$ as at $w_4$. The proof is by induction on $\theta$. For variables this holds because $p$ is false at $w_1$, $w_3$ and true at $w_2$, $w_4$, and every other variable is false everywhere; the Boolean cases are immediate. Let $\theta$ satisfy the claim and let $i\in\{a,b\}$. Each of the two classes of $i$ in $N$ contains one state of the pair $w_1,w_3$ and one state of the pair $w_2,w_4$. Hence $\theta$ is true in all states of one class of $i$ if and only if it is true in all states of the other class, and therefore $K_i\theta$ has the same truth value at all four states of $N$. This proves the claim. It also shows that for every $\chi'\in\Lel$ the formula $K_b\chi'$ has the same truth value at all states of $N$.

Let $\psi':=\top$. Then $K_a\psi'$ is true in all states of $N$. Let $\chi'\in\Lel$. If $K_b\chi'$ is false at $w_1$ in $N$, then \eqref{eq:second} holds trivially. Otherwise $K_b\chi'$ is true in all states of $N$, so $N^{K_a\psi'\wedge K_b\chi'}=N$. In $N$ both $w_2$ and $w_4$ are present, so $\varphi$ is true at $w_1$.

Case 2: $\ext{K_b\chi}{\M}=\{w_1,w_4,w_5\}$. Then $N$ has the states $w_1,w_4$; the classes of $a$ in $N$ are $\{w_1\}$ and $\{w_4\}$, and $b$ has the single class $\{w_1,w_4\}$. Let $\psi':=\neg p$. Then $K_a\psi'$ is true at $w_1$ in $N$, and its extension in $N$ is $\{w_1\}$. Let $\chi'\in\Lel$. If $K_b\chi'$ is false at $w_1$ in $N$, then \eqref{eq:second} holds trivially. Otherwise $K_b\chi'$ is true in both states of $N$ by Lemma~\ref{lem:moves}, and $N^{K_a\psi'\wedge K_b\chi'}$ has the single state $w_1$. There $w_2$, $w_4$ and $w_5$ are absent, so $\varphi$ is true at $w_1$.
\end{proof}

\begin{remark}\label{rem:idea}
The state $w_5$ is what allows $b$ to single out its own class $\{w_1,w_4,w_5\}$ by a formula. In $\M$ agent $b$ can therefore remove $w_2$. After $a$ has removed $w_5$, the remaining cycle is symmetric, and every move of $b$ that is true at $w_1$ is true in all its states, so it removes nothing. So $b$ can remove $w_2$ only at once, simultaneously with $a$'s first announcement, and then $a$ answers in the second round by removing $w_4$. If $b$ does not remove $w_2$, then $a$ does nothing in the second round. In both cases $a$ makes the two sides of $\varphi$ agree. With a single announcement $a$ would have to guess which of the two things $b$ is going to do.
\end{remark}

\begin{remark}[More agents]\label{rem:more}
The same counterexample works for every set $\Ag$ of agents and every $G$ with $\varnothing\neq G\neq\Ag$. Choose $a\in G$ and $b\in\Ag\setminus G$, take the states, the valuation and the relations of $a$ and $b$ from Definition~\ref{def:m5}, and give every other agent the universal relation. For such an agent $c$ and every submodel $N$, the formula $K_c\theta$ is true either in all states of $N$ or in none, so every move of $c$ at a state of $N$ has extension $N$. Hence \eqref{eq:star} holds with $\cdia{G}$ in place of $\cdia{a}$, and the proof of Theorem~\ref{thm:gg} goes through; in Case~1 the induction step for $K_c$ is immediate, since $K_c\theta$ has the same truth value at all states of $N$. For $G=\varnothing$ and $G=\Ag$ formula $\fA$ is valid. If $G=\Ag$, the only move of the opponents is $\top$, so $\cdia{\Ag}$ has the truth condition of the GAL operator $\gdia{\Ag}$, for which $\fA$ is valid \cite{ABvDS10}. If $G=\varnothing$ and $\M,w\models\cdia{\varnothing}\cdia{\varnothing}\varphi$, then the trivial move of all agents gives $\M,w\models\cdia{\varnothing}\varphi$.
\end{remark}

The counterexample in Theorem~\ref{thm:gg} has five states. We do not know a smaller one.

\begin{conjecture}\label{conj:min}
Let $\Ag=\{a,b\}$. If $\M$ is a model with at most four states, then $\cdia{a}\cdia{a}\varphi\to\cdia{a}\varphi$ is true in every state of $\M$, for every formula $\varphi$ of CAL.
\end{conjecture}

\FloatBarrier

\end{document}